\documentclass[final,3p,twocolumn]{elsarticle}
\usepackage[T1]{fontenc}
\usepackage{newtxtext,newtxmath}
\usepackage{amsmath}
\usepackage{physics}
\usepackage{fancyhdr}

\begin{document}
\newcommand\beq{\begin{equation}}
\newcommand\eeq[1]{\label{#1}\end{equation}}
\newcommand\eqn[1]{Eq.\ (\ref{#1})}
\newcommand\bef{\begin{figure}}
\newcommand\eef[1]{\label{fg:#1}\end{figure}}
\newcommand\fgn[1]{Figure \ref{fg:#1}}
\newcommand\scn[1]{Section \ref{sec.#1}}
\newcommand{\txt}{\textstyle}
\newcommand{\tchi}{T_\chi}
\newcommand{\td}{T_d}
\newcommand{\lf}{L_{\scriptscriptstyle F}}
\newcommand{\tT}{{\scriptscriptstyle T}}
\newcommand{\rE}{\rho_{\scriptscriptstyle EE}(\omega)}
\newcommand{\gE}{G_{\scriptscriptstyle EE}(\tau)}
\newcommand{\kE}{\kappa_{\scriptscriptstyle E}}
\newcommand{\kB}{\kappa_{\scriptscriptstyle B}}
\newcommand{\lms}{\Lambda_{\overline{\scriptscriptstyle MS}}}
\newcommand{\lqcd}{\Lambda_{\scriptscriptstyle QCD}}
\newcommand{\qqp}{\bar{q} \gamma_5 q}
\newcommand{\qqb}{\bar{q} q}
\newcommand{\md}{m_{\scriptscriptstyle D}}
\newcommand{\mq}{m_{\scriptscriptstyle q}}
\newcommand{\Mq}{M_{\scriptscriptstyle Q}}
\newcommand{\ks}{\cosh \omega(\tau-\beta/2)}
\newcommand{\ka}{\sinh \omega(\tau-\beta/2)}
\newcommand{\kd}{\sinh \omega \beta/2}
\newcommand{\inw}{\int_0^\infty \frac{d\omega}{\pi}}
\newcommand{\khq}{\kappa_{\scriptscriptstyle HQ}}
\newcommand{\ruv}{\rho_{\scriptscriptstyle \rm UV}}
\newcommand{\tc}{T_c}
\newcommand{\nc}{N_c}
\newcommand{\nf}{N_{\scriptscriptstyle F}}
\newcommand{\cf}{C_{\scriptscriptstyle F}}
\newcommand{\ca}{C_{\scriptscriptstyle A}}
\newcommand{\co}{C_{\scriptscriptstyle O}}
\newcommand{\cuu}{\chi_{uu}}
\newcommand{\cud}{\chi_{ud}}
\newcommand{\rud}{R_{ud}}
\newcommand{\oom}{\mathcal{O}\left(\frac{\txt 1}{\txt
    M_{\scriptscriptstyle Q}}\right)}
\def\og(#1){\mathcal{O}\left(g^{#1}\right)}
\def\chn(#1)(#2){\chi_{#1 #2}}
\def\onc(#1){\mathcal{O} \left( N_c^{#1} \right)}
\begin{frontmatter}

\title{On the nature of the high temperature phase of QCD}

\author[a]{Saumen Datta}

\affiliation[a]{organization={Department of Theoretical Physics,
    Tata Institute of Fundamental Research},
            addressline={Homi Bhabha Road}, 
            city={Mumbai},
            postcode={400005}, 
            country={India}}

\begin{abstract}
  At $\tchi \approx$ 155 MeV, hadronic matter at zero
  baryon density undergoes a crossover to a chiral symmetry restored
  phase, commonly dubbed {\em quark-gluon plasma} (QGP). 
  For temperatures up to a few times $\tchi$, the QGP is very strongly
  interacting and difficult to handle theoretically. This has led to
  efforts to find a simple description of the medium in terms of some
  degrees of freedom other than quarks and gluons.

  Based on some counterintuitive lattice results in the chiral
  symmetry restored phase and large $\nc$ arguments, it has recently
  been proposed that the chiral symmetry restoration does not lead to
  deconfinement of the color degrees of freedom. In this
  report I will examine whether such a picture is consistent with
  what we know about this phase from lattice.
\end{abstract}
\end{frontmatter}

\section{Introduction}
\label{sec.intro}
Hadronic matter at zero baryon chemical potential undergoes a
crossover \cite{Aoki:2006we} to a chiral
symmetry restored phase at finite temperatures. The chiral
symmetry is only approximate due to the finite mass $\mq$ of the light
quarks. But the symmetry breaking is small,
$\frac{\txt \mq}{\txt \lqcd} \ll 1$, and therefore the crossover can
be studied very well with a well-defined ``almost'' order parameter. Various
observables (for this presentation ``observable'' refers to gauge
invariant quantities that can be calculated on the lattice) sensitive
to the chiral symmetry have been calculated on the lattice, leading to
a precise value for the crossover temperature $\tchi=156.5 \pm 1.5$
MeV \cite{HotQCD:2018pds}.
Since it is a crossover, $\tchi$ itself may have a spread depending on
the quantity being looked at, but various
reasonable definitions of $\tchi$ seem to converge in this narrow
region.

Thermodynamic quantities like energy density, pressure
and entropy density show a rapid rise above $\tchi$
\cite{HotQCD:2014kol}. This behavior is what one may associate with
deconfinement: while a hadronic medium will be dominated by three pion
degrees of freedom, a deconfined medium of quarks and gluons will have
$\nc \times \nf$ quarks with each quark having four degrees of freedom,
and $\nc^2 -1$ gluons, each with two degrees of freedom. However, a
precise definition of deconfinement and an associated order parameter
can be formed only in the limit $\mq \to \infty$, a condition badly
violated in nature. Besides, $\tchi < \lms$ and so the medium is very
strongly interacting up to a few times $\tchi$. As a result, the
chiral symmetry restored phase behaves very differently
from the intuitions of a weakly coupled quark gluon plasma. So it is a valid
question to ask, whether one can have an alternate description of the
medium above $\tchi$ which is simpler to understand than the
formidable description of {\em strongly interacting quarks and
  gluons}.

Lattice QCD is our tool to study the strongly interacting
finite temperature phase in equilibrium. Unfortunately, it is not
suitable for answering every question, and it cannot directly
investigate the structure of the phase. On the lattice
the observable associated with deconfinement is the Polyakov loop
$\lf$, and observables constructed from it. 
$\lf$ is an exact order parameter in the $\mq \to \infty$
limit, but it changes rather smoothly across the chiral transition
temperature, making it difficult to define a deconfinement temperature using
it. Lattice studies of $\lf$ and associated observables sensitive to
deconfinement commonly conclude that they show nontrivial behavior
at a temperature very close to $\tchi$ if not exactly at $\tchi$,
and therefore align $\tchi$ with deconfinement \cite{Bazavov:2016uvm,
  Borsanyi:2025lim}. However, there have been other suggestions,
some of them inspired by counterintuitive behavior of some observables 
seen in lattice studies. It has also been proposed that the chiral symmetry
restored phase is confined, or partially confined. Here we examine
whether such a picture is consistent with existing lattice studies.

In \cite{Rohrhofer:2019qal} an interesting approximate enhanced
symmetry pattern $SU(2)_{\scriptscriptstyle CS} \otimes SU(\nf)$ of
the mesonic Matsubara correlators above $\tchi$ was observed, where
$SU(2)_{\scriptscriptstyle CS}$ has generators $\Sigma = \{ \gamma_k,
\; -i \, \gamma_5 \, \gamma_k, \; \gamma_5 \}$ (see
\cite{Glozman:2022zpy} for a review). Based on analogy with studies at
$T=0$, where low-lying modes of the Dirac operator are removed by hand,
leading to chiral symmetry restoration without destroying confinement,
it was proposed that the phase above $\tchi$ has a similar behavior:
confining, but chiral symmetry restored. In \scn{odg} we examine the
hypothesis that the quark modes are confined above $\tchi$, by looking
at the correlation between different quantum numbers in the medium.

Another interesting proposal has been that there is an intermediate
regime above $\tchi$ where the quark modes are liberated but not the
gluon modes. This suggestion is base on intuition from large $\nc$,
and talks about the hadron gas phase for $T < \tchi$ with energy
density, pressure $\onc(0)$, a quark-glueball phase for $\tchi < T <
\td$, where $\td \sim$ the deconfinement temperature in the pure gauge
theory, and the QGP phase for $\td < T$. While the theoretical premise
is interesting, one should note that the energy density, pressure
calculated from the lattice do not show two regions of rapid change,
so one can at most think of a very broad crossover from the second to
the third phase. Howver, as we will argue in \scn{hqdg}, even such a
broad crossover is not in agreement with some lattice observables,
unless one makes a picture of the glueball gas which is very far from
a weakly interacting gas. A description based on degrees of freedom
other than quarks and gluons is useful only if the description in
terms of the new modes is simple.

\section{Light quark states and off-diagonal quark
  number susceptibilities}
\label{sec.odg}
Let me first clarify the question I want to discuss: whether the
useful description for thermodynamic degrees of freedom are
predominantly meson-like rather than quark-like in the phase above
$\tchi$. This is a different question from asking whether some meson-like
correlations can survive above $\tchi$. We will discuss this further
at the end of this section.

It is easy to see that quantum numbers like charge, baryon number etc
are carried by quark-like states in the
plasma right after $\tchi$. In fact, a suitable class of observables
to establish
the existence of quark-like constituents was already suggested in
\cite{Koch:2005vg}, and has been calculated on the lattice
\cite{Gavai:2005yk,Bazavov:2013dta, Bellwied:2015lba, Datta:2016ukp}.
The idea is to look at the correlation between
different quantum numbers carried by the quarks: this correlation is
very different between the hadronic and the quark phase.

While Ref. \cite{Koch:2005vg} discussed the
experimentally accessible
correlation between baryon and strangeness numbers, for the discussion
on the lattice the correlation between the flavor quantum numbers
\cite{Gavai:2005yk, Majumder:2006nq} is more straightforward, and
gives a direct window into the constituent structure of the plasma.

Let us take $\nf$ = 2 \cite{Datta:2016ukp}. Define the generalized
correlations
\beq
\chn(n)(m) =  \frac{\partial^{n+m} P}{\partial 
  \mu_u^{n} \: \partial \mu_d^{m}} \, .
\eeq{corr}
For $n=m=1$, $\chn(1)(1) \equiv \chi_{ud}$ calculates the correlation
between the $u$ and $d$ flavor quantum numbers in the plasma.
$\chn(n)(m)$ is the
generalization of it, and calculates the correlated fluctuation of the
$u$ and $d$ flavor quantum numbers when both $n$ and $m$ are
non-zero.

In the chiral symmetry broken phase below $T_c$ the $u,d$ quantum
numbers are largely carried by mesons, e.g.,
$\pi^+(u \bar{d}), \pi^-(\bar{u} d)$. Therefore one expects a strong
anticorrelation between these
quantum numbers. On the other hand, in a phase where these quantum
numbers are carried by quarks, one expects very small
$\chi_{ud}$. A lattice study of the correlation
indeed finds that 
$\chi_{ud}$ goes from a negative value to a very small value right as
we cross $\tchi$ \cite{Gavai:2005yk, Datta:2016ukp}.

Could this small value be explained by a change of mass pattern of the
mesonic excitations at $\tchi$? One can take out that possibility by taking
ratio of $\chi_{ud}$ with
$\chi_{20} \equiv \chi_{uu}$ \cite{Majumder:2006nq}. Let us first
write down the expression for pressure of a hadron resonance gas:
\begin{eqnarray}
  P(\{\mu\}, T) &=& \sum_{m \in M} P_m(T) e^{-\sum_k q_k(m) \mu_k/T}
  \nonumber \\
  &+& \sum_{b \in B} P_b(T) e^{-\sum_k q_k(b) \mu_k/T} \label{hrg}
  \\ P_{m,b}(T) &=& g \int \frac{d^3k}{8 \pi^3} \log \left( 1 \mp
  e^{-E_{m/b}(k)/T} \right)
  \label{pressure} \end{eqnarray}
where the $P_m, P_b$ denote the pressure at temperature $T$ due to
the mesonic mode $m$ and the baryonic mode $b$, respectively, for
$\mu =0$. $g$ is the spin and isospin degeneracy factor, and
$q_k$ is the charge of the meson/baryon for the chemical
potential $\mu_k$. In a medium populated with the meson
modes,
\beq
\chi_{uu} = \sum_m P_m(T) = - \chi_{u d} \Longrightarrow R_{ud} =
\frac{\chi_{ud}}{\chi_{uu}} \approx -1
\eeq{rud}
while $R_{ud} \approx 0$ in the deconfined plasma. In \fgn{rud} we
show this ratio in a two-flavor calculation \cite{Datta:2016ukp}.
$\rud$ shows a sharp rise to a small value $\approx 0$ right
after $\tchi$, indicating that the $u,d$ flavors become independent
right after $\tchi$.

\bef
\centering
\includegraphics[width=7.5cm]{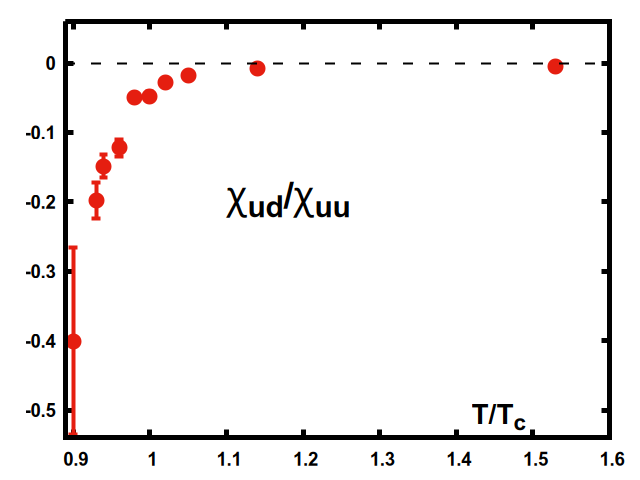}
\caption{The ratio $\rud$ for $\nf = 2$. In a mesonic medium
  of two-flavor QCD, it is supposed to go to -1, whereas for a quark
  gas it is small.}
\eef{rud}

The presence of baryonic modes, however, increase the ratio $\rud$
from -1: the $uud$ and $udd$ baryons contribute positively to
$\cud$. Is it possible to have the meson and baryon masses shift in
such a way that $R_{ud}$ becomes small across $\tchi$? Then we have
\begin{eqnarray}
\cud &=& - \sum_{m \in \{u\bar{d}\}} P_m \; + \; 2 \sum_{b \in \{ uud \} }
P_b, \nonumber \\
\cuu &=& \sum_{m \in \{u\bar{d}\}} P_m \; + \; \frac{5}{2} \sum_{b \in \{ uud \} }
P_b \label{cud}
\end{eqnarray}
With the hadronic mass patterns changing, one can get a small $\cud$
even in a hadronic medium if $\sum_{m \in
  \{u\bar{d}\}} =2 \sum_{b \in \{ uud \} } P_b$. However, one can
examine then the higher order correlation functions. In particular,
\beq
\chi_{22} =  \sum_{m \in \{u\bar{d}\}} P_m \; + 4 \sum_{b \in \{ uud
  \} } P_b
\eeq{c22}
and if we put the above condition for the smallness of the $\cud$, it
immediately follows that $\frac{\txt T^2 \chn(2)(2)}{\txt \chi_{uu}} \approx
\frac{\txt 4}{\txt 3}$, whereas the ratio $\to 0$ in a deconfined
phase. Including $uuu$ baryons will only change $\cuu$, and will change
the ratio slightly. In \fgn{c22} we show this ratio across $\tchi$, using the
lattice data of \cite{Datta:2016ukp}. The figure clearly shows that
above $\tc$ the flavor correlations are of those of a medium of quarks
rather than of confined mesons and baryons.

\bef
\centering
\includegraphics[width=7.5cm]{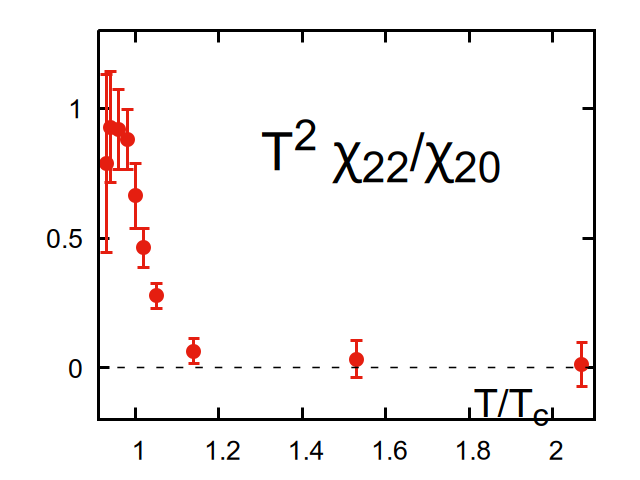}
\caption{The ratio $\rud$. If $\chi_{ud}$ becomes small due to a
  cancellation between the meson and baryon contribution,this ratio
  $\sim \frac{\txt 4}{\txt 3}$. Instead
  it approaches the quark gas value above $\tchi$.}
\eef{c22}

These are results for a two-flavor theory, with a light quark a little
heavier than the physical ($m_\pi/m_\rho \approx 0.4$).
For $\nf=3$ the simple relations used here
do not hold. However, one can easily construct combinations that give
very different values betwen a quark gas and a hadronic gas, and the
correlations are seen to approach the values expected in a quark gas
(with interactions) \cite{Bazavov:2013dta, Bellwied:2015lba}.

The flavor correlations clearly demonstrate that the quark quantum
numbers are not confined above $\tchi$. As I mentioned in the
beginning of the section, this is a different question from asking
whether there can be correlations between $\qqb$ above $\tc$. Even in a
deconfined state the quarks can interact, and the interaction between
the $\qqb$ in a mesonic state can show a certain symmetry pattern, as
observed in \cite{Rohrhofer:2019qal}. Similarly, broad peaks in
mesonic spectral functions can survive for some time above $\tc$, as
seen in \cite{Bala:2023iqu}. But the thermodynamics is not dominated
by these states.

\section{Gluonic structure}
\label{sec.glue}
Is it possible to have a phase above $\tc$ where the gluonic modes are
confined into glueballs, while the quark modes are quasifree? This has been
suggested as one way of explaining the nontrivial mode above
$\tchi$. The picture is based on a subtle large $\nc$ argument. The pure
gluonic theory has a deconfinement transition at $\td \approx$ 310
MeV $\approx 2 \tchi$. Lattice calculations in $SU(\nc)$ theory with
$\nc$ up to 10 suggest that
$\td$ changes very mildly with $\nc$, with $\frac{\txt \td}{\txt \lms}$
at $\nc \to \infty$ within 10\% of its value for $\nc = 3$
\cite{Lucini_2004, Datta:2009jn}. The deconfinement transition for
pure gauge theory is first order (for $\nc > 2$), 
so one also expects a first order deconfinement transition for large
enough $\mq$. A recent calculation estimates the end of the first
order region at $m_\pi \approx$ 4 GeV for $\nc = 3$, where $\pi$
refers to the lightest $\qqp$ pseudoscalar
\cite{Cuteri:2020yke}. Since the quark loops become subdominant as
$\nc$ increases, one would expect the first order region to extend to
lower and lower $m_\pi$ as $\nc$ increases. In the large $\nc$ limit
one may expect to see the first order deconfinement transition at a
value close to $\td$ even at light quark masses similar to those
seen in nature \cite{Datta:2010sq}. On the other hand, the argument
for the crossover of the chiral transition does not change with
$\nc$. A study of the chiral transition at $\nc$ = 3,4,5 found that
the temperature dependence of the chiral condensate $\Sigma$ varies
very little with $\nc$ \cite{DeGrand:2021zjw}. This suggests
that $\tchi$ is approximately independent of $\nc$, with no hint of
sharpening of the transition.

These arguments, supported by lattice results at moderate values of
$\nc$, suggest that at large $\nc$ one will have two separate
transitions, a chiral symmetry restoring transition at a temperature
close to $\tchi(\nc=3)$ and a deconfinement transition around
$\td(\nc=3)$ \cite{Cohen:2023hbq,Fujimoto:2025sxx}. If one wants to
extrapolate to $\nc=3$, to be consistent with \scn{odg} one can take
the phase between $\tchi$ and $\td$ to be one with the quark degrees
liberated while the gluons are
confined. \footnote{Ref. \cite{Cohen:2023hbq} talked about a mesonic
state with very large, overlapping mesons.} This phase has $\onc(1)$
energy density and pressure. Then at $\td$ the gluons are released,
and these quantities become $\onc(2)$.

The argument can be buttressed by arguments similar to that leading to
the Hagedorn temperature \cite{Cabibbo:1975ig}. The counting of
Hagedorn spectrum becomes exact at large $\nc$, and one can argue
for a transition from glueball gas to gluon plasma at $T \sim \td$.
On the other hand, the meson masses are largely independent of $\nc$,
and one has a Hagedorn temperature at $T \sim \tchi$ \cite{Fujimoto:2025sxx}. 

One problem with visualising this release of the gluon modes at $\td$
at $\nc=3$ is that the thermodynamic quantities have been calculated
carefully on the lattice, and they do not provide any hint of a rapid
change of the energy or pressure at $\td$. Still, a feasible (if
complicated) picture with large masses for the gluons after $\td$
was constructed \cite{Fujimoto:2025sxx}, which is consistent with the
entropy curve obtained from the lattice.

I argue next that this picture will run into problems with
the lattice measurements of the heavy quark diffusion coefficient
$\kappa$.

\subsection{Heavy quark diffusion coefficient}
\label{sec.hqdg}
For investigating whether the plasma can be understood as constituted
of glueballs for dynamical purposes, one interesting probe about which
lattice gives us insight is the heavy quark energy loss. In
relativistic heavy ion collision experiments, heavy quarks are
valuable probes because they are created early in the collision and
interact with the medium constituents throughout the evolution of the
medium. A study of their momentum spectrum can therefore give
information about the medium constituents. For our purpose, what is
important is that for low momentum heavy quarks, the energy loss
pattern can be described by a Langevin formalism with only one medium
input: the heavy quark diffusion coefficient $\kappa$. This
quantity has been calculated for equilibrium plasma using both lattice
QCD and kinetic theory. Since we are considering heavy quarks with
$\Mq \gg T, \lms,$ the heavy quark can be treated
nonrelativistically. Then its energy loss can be calculated from a
diffusion coefficient calculated from color electric and magnetic
field correlators. To $\oom$ the heavy quark momentum difusion
constant can be written as \cite{Bouttefeux:2020ycy, Banerjee:2022uge}
\beq
\kappa \approx \kE \; + \; \frac{2}{3} \, \langle v^2 \rangle \, \kB
\eeq{kap}
where $\kE$ can be connected to the color electric field diffusion:
\beq
\kE = \lim_{\omega \to 0} \, \frac{2T \, \rE}{\omega}
\eeq{kapE}
and $\rE$ is the color electric field spectral function, that can be
calculated from the correlator \cite{Casalderrey-Solana:2006fio,
  Caron-Huot:2009ncn}
\beq
\gE  = - \frac{1}{3 \lf} \sum_{i=1}^3 
  \langle U(\beta, \tau; \vec{x}) \, E^i(\tau; \vec{x}) \,
  U(\tau, 0; \vec{x}) \, E^i(0; \vec{x}) \rangle_\tT .
\eeq{gE}
Here $\beta=1/T, \ U(\tau_1, \tau_2; \vec{x})$ is the timelike Wilson
line connecting the points $(\tau_1, \vec{x})$ and $(\tau_2,
\vec{x})$, $\lf$ is the Polyakov
loop, and $i$ denotes the space coordinates. $\kE$ has been calculated
in lattice QCD, both in pure gauge theory \cite{Banerjee:2011ra,
  Francis:2015daa,Banerjee:2022gen,Brambilla:2022xbd} and in full QCD
\cite{HotQCD:2025fbd}. It has also been calculated in
next-to-leading-order in kinetic theory \cite{Caron-Huot:2008dyw}.
$\kB$ can be calculated similarly on the lattice
from the $B$ field correlator \cite{Banerjee:2022uge,HotQCD:2025fbd},
but its perturbative expansion is regularized by the
nonperturbative magnetic mass \cite{Laine:2021uzs}, which makes a
direct comparison with perturbation theory difficult. 

Our interest in perturbation theory is not for a direct
comparison with lattice, but to figure out what causes the large value
of $\kappa$. In leading order, the momentum loss is caused by $t$
channel scatterings with the thermal quarks and gluons (\fgn{LO}). Here
the gluon propagator is Debye screened, and
\beq
\kappa \equiv \frac{1}{3} \int d^3q \; \frac{d\sigma}{d^3q} \; q^2 \; .
\eeq{klo}

\bef
\centering
\includegraphics[width=7.5cm]{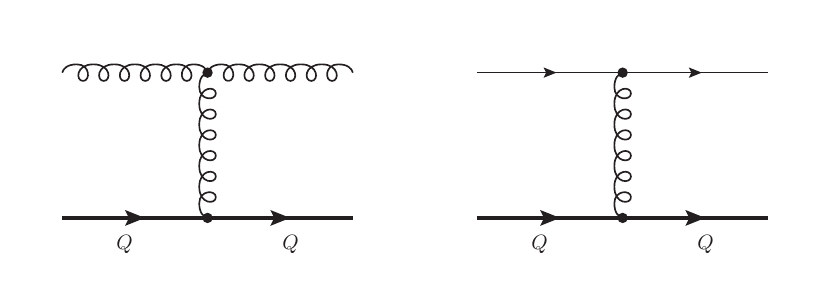}
\caption{The leading order diagrams contributing to $\kappa$: $t$
  channel scattering of thermal gluons and quarks.}
\eef{LO}

The next corrections come from overlapping diagrams. The total
expression is
\begin{eqnarray}
\frac{\kappa}{T^3} &=& \frac{\cf \, g^4}{18 \pi} \left( \left( \nc
+ \frac{\nf}{2} \right) \, \left( \log \frac{2 T}{\md} \, + \,
\xi \right)  \right. \nonumber \\ &+& \left. \frac{\nf \, \log 2}{2} 
\; + \; \frac{\nc \, \md}{T} \, C \; + \; \og(2) \right)
\label{knlo}
\end{eqnarray}
with $\xi \approx -0.64718$ and $C \approx$ 2.3302
\cite{Caron-Huot:2009ncn}. From \eqn{knlo} we
can gauge the thermal quark and gluon contributions. In \fgn{kE} we
show the lattice results for $\kE$ from \cite{HotQCD:2025fbd} in a
temperature range from $\gtrsim \tchi$ to 500 MeV, along with
\eqn{knlo}. We have taken the scale $\mu=2 \pi T$, and the dotted
lines show the $\mu/T \in [\pi, 4 \pi]$ band. In the plot we also
show \eqn{knlo} with $\nf = 0$. Note that this is just to show the
contribution coming directly from medium gluons, and is not the result
for gluonic plasma: we have only set the explicit $\nf$ to 0, while
$\nf$ also enters in $\md$ and the scale and running of the coupling.
Most of the contribution to $\kE$ comes from the $\frac{\txt \nc
  \md}{\txt T} C$ term. 

\bef
\centering
\includegraphics[width=7.5cm]{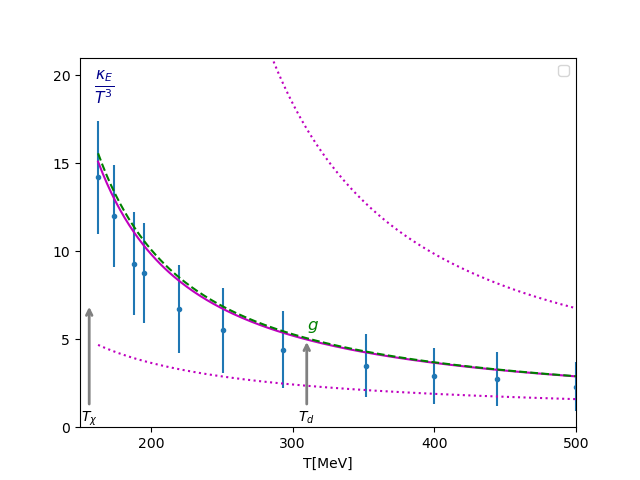}
\caption{$\kE/T^3$ calculated in \cite{HotQCD:2025fbd} for 2+1 flavor
  QCD with nearly physical pion. The red line shows the NLO perturbative
  expression in \cite{Caron-Huot:2009ncn} with $g^2(\mu=2 \pi T)$, and
  the dotted lines show the band for $\mu \in [\pi, 4 \pi] T$. The
  green dashed line shows the gluon contribution, obtained by setting
  th explicit $\nf$ = 0 in \eqn{knlo}.}
\eef{kE}

Where does this term come from? As explained in
\cite{Caron-Huot:2009ncn}, about a third of it
($C_{2 \to 2} \approx 0.8356$) comes from the soft, $k \sim g T$
region of the gluon scattering in \fgn{LO}. The remainder comes from
the ultrasoft gluon dynamics at NLO. It is these dynamics that give
rise to the large momentum diffusion and the small relaxation time 
of the heavy quark above $\tchi$.
A medium where the gluons are confined in color singlets will not give
rise to this term, and therefore it will be very dificult to explain
the large $\kappa$. Glueball-heavy quark interaction cross-section
will be necessarily small.

Can't a large density of glueballs compensate for the small
cross-section? Heavy quark interaction with hadrons are also small,
but close to $\tchi$, $\kappa$ must be approaching the QGP value, since we
only have a cross-over at $\tchi$. Yes, that is true, but then the
glueball contribution will be small near $\tchi$ and will rise sharply
near $\td$, the ``Hagedorn temperature'' for glueballs. This is exactly
the behavior found in hadron gas calculations of $\kappa$ as one
approaches $\tchi$ from below \cite{He:2011yi,
  Torres-Rincon:2021yga}.

While I have discussed only $\kE$ above, $\kB$ has also be measured on
the lattice. $\kB$, and therefore $\kappa$, show qualitatively similar
temperature dependence as \fgn{kE} \cite{HotQCD:2025fbd, Banerjee:2022uge}.
The behavior expected for a glueball gas is
illustrated in \fgn{kappacartoon} below. Instead, what we find is a
slow and smooth diminishing of $\kappa/T^3$, due to the logarithmic
weakening of the coupling $g$. \fgn{kE} quite seriously constrains
the possibility of the $\tchi-\td$ scenario. 

\bef
\centering
\includegraphics[width=7.5cm]{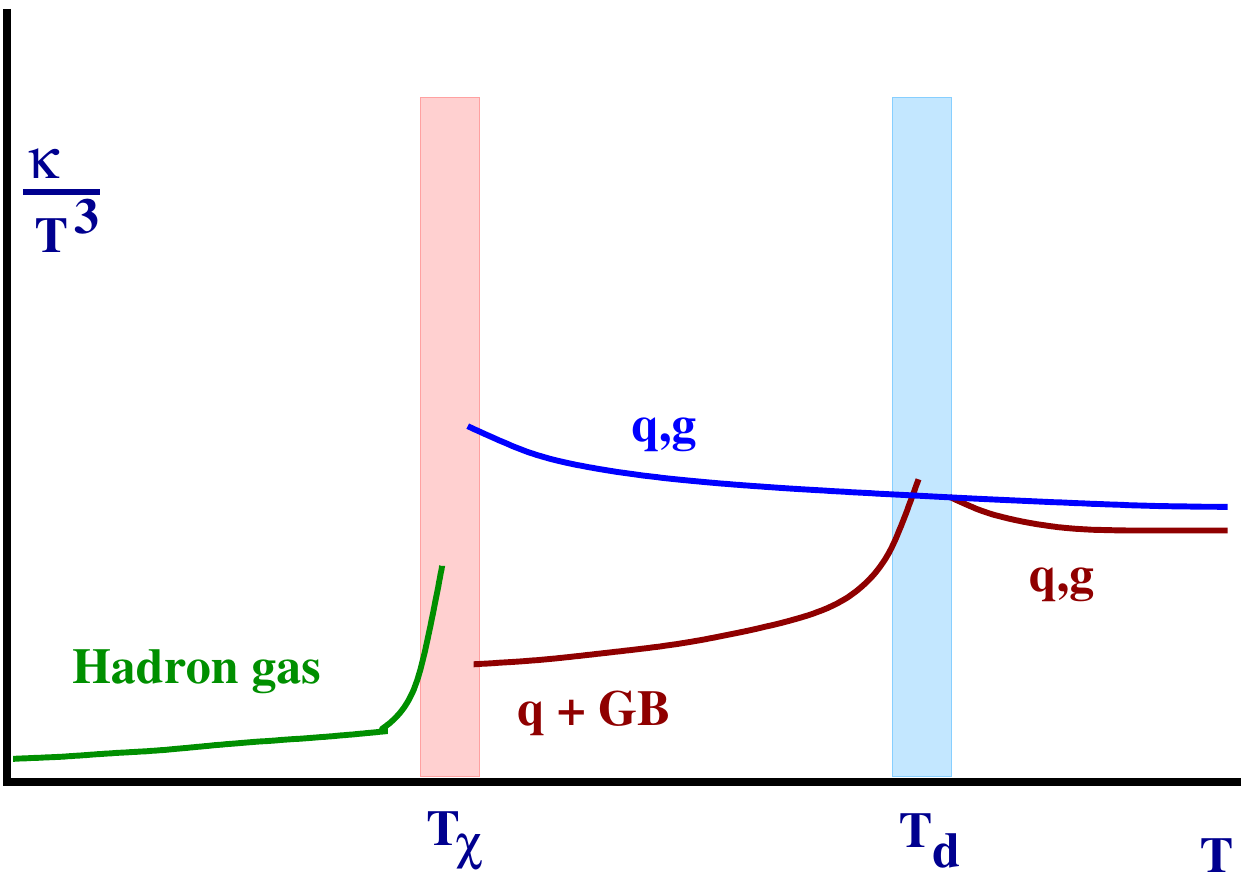}
\caption{Expected qualitative variation of $\kappa/T^3$ with
  temperature. Below $\tchi$ we see hadron gas behavior. Above it
  the blue line shows the qualitative behavior expected in quark-gluon
  plasma: $\frac{\kappa}{T^3} \sim g^4 \log g$ large as $g$ is large
  near $\tchi$, then decreases as $g \sim \frac{1}{\log
    (T/\Lambda)^2}$. The lattice data shows this trend. The brown line
  shows the behavior expected if we had a quark+glueball gas phase.}
\eef{kappacartoon}

I believe that a picture of the plasma with gluons confined into color
singlets in the $\tchi \to 2 \tchi$ region will face similar
difficulty in reproducing other transport coefficients, 
e.g., the small shear viscosity $\eta/s$ seen in experiments, or
the large energy loss of jets. However, these quantities
have not been calculated on the lattice as well as $\kappa$ has been.

\section*{Acknowledgements}
I acknowledge the use of OpenAI's ChatGPT for conceptual discussions
and for literature search. 
This research is supported by the Department of Atomic
Energy, Government of India, under Project Identification Number
RTI-4012  and RTI-4013. 

\bibliographystyle{elsarticle-num}
\bibliography{references}
\end{document}